\documentclass[aps,prb,reprint,groupedaddress,showkeys,
superscriptaddress,footinbib]{revtex4-2}
\usepackage{amsmath, amssymb, bm, graphicx, booktabs, siunitx, 
xcolor, hyperref}
\usepackage{orcidlink, soul}

\begin{document}
	\title{Hidden topology and depth-dependent helicity of 
	magnetic bubbles in ferrimagnetic DyCo$_3$ thin films}

	\author{Kauser Zulfiqar\,\orcidlink{0009-0004-5639-4114}}
	\email[]{kauser.zulfiqar@mpsd.mpg.de}
	\affiliation{Max Planck Institute for the Structure and 
	Dynamics of Matter, 22761, Hamburg, Germany.}
	\affiliation{Center for Free-Electron Laser Science, 22761, 
	Hamburg, Germany.}
	\affiliation{Department of Physics, University of Hamburg, 
	20355, Hamburg, Germany.}

	\author{Martin Lang\,\orcidlink{0000-0001-7104-7867}}
	\email[]{martin.lang@mpsd.mpg.de}
	\affiliation{Max Planck Institute for the Structure and 
	Dynamics of Matter, 22761, Hamburg, Germany.}
	\affiliation{Center for Free-Electron Laser Science, 22761, 
	Hamburg, Germany.}

	\author{Swapneel Amit Pathak\,\orcidlink{0000-0003-3840-955X}}
	\affiliation{Max Planck Institute for the Structure and 
	Dynamics of Matter, 22761, Hamburg, Germany.}
	\affiliation{Center for Free-Electron Laser Science, 22761, 
	Hamburg, Germany.}

	\author{Dieter Lott\,\orcidlink{0000-0002-7301-1873}}
	\affiliation{Institute for Materials Research, 
	Helmholtz-Zentrum Hereon, 21502 Geesthacht, Germany}

	\author{Hans Fangohr\,\orcidlink{0000-0001-5494-7193}}
	\affiliation{Max Planck Institute for the Structure and 
	Dynamics of Matter, 22761, Hamburg, Germany.}
	\affiliation{Center for Free-Electron Laser Science, 22761, 
	Hamburg, Germany.}
	\affiliation{University of Southampton, SO171BJ, Southampton, 
	UK}
	
	\author{Guido Meier\,\orcidlink{0000-0001-5618-2155}}
	\affiliation{Max Planck Institute for the Structure and 
	Dynamics of Matter, 22761, Hamburg, Germany.}
	\affiliation{Center for Free-Electron Laser Science, 22761, 
	Hamburg, Germany.}
	
	\author{Samuel J. R. Holt\,\orcidlink{0000-0003-3323-8958}}
	\affiliation{Max Planck Institute for the Structure and 
	Dynamics of Matter, 22761, Hamburg, Germany.}
	\affiliation{Center for Free-Electron Laser Science, 22761, 
	Hamburg, Germany.}

\date{\today}

\begin{abstract}
	Magnetic textures inferred from projected imaging contrast 
	can conceal different three-dimensional spin structures and 
	topologies. Motivated by X-ray imaging of a 
	\SI{50}{\nano\metre}-thick ferrimagnetic DyCo$_3$ film, we 
	use micromagnetic simulations to resolve the internal 
	structure of magnetic bubbles in this system. At zero 
	Dzyaloshinskii–Moriya interaction (DMI), we find two 
	metastable bubble states with nearly identical out-of-plane 
	magnetization profiles. One is a continuously wound type~1 
	bubble with topological charge $|Q|\simeq 1$ in every layer. 
	The other is a type~2 bubble whose Bloch-line-like defects 
	suppress $Q$ in the film interior. Layer-resolved fitting 
	shows that the type~1 bubble has an almost cylindrical core 
	but a helicity that twists through the film thickness, driven 
	by the depth-dependent demagnetising field. Interfacial DMI 
	biases the wall towards N\'eel chirality and changes the 
	bubble radius and wall width. A reduced parameter sweep maps 
	the competition between effective anisotropy and DMI. 
	Simulated imaging shows that normal-incidence X-ray 
	microscopy cannot distinguish the two bubble states. In 
	contrast, the differential contrast from opposite tilts in 
	the $xz$ plane separates them clearly, and Lorentz 
	transmission electron microscopy provides a complementary 
	fingerprint. These results offer an experimentally testable 
	route to resolving hidden bubble topology in ferrimagnetic 
	thin films.
\end{abstract}


\maketitle

\section{Introduction}
Magnetic skyrmions~\cite{skyrme1962a, rossler2006,muhlbauer2009a, 
yu2010, nagaosa2013d, finocchio2016a, zhang2023, 
wiesendanger2016} are localized non-collinear spin textures. For 
a continuous two-dimensional magnetization field that approaches 
a uniform direction at the boundary, their winding is quantified 
by an integer topological charge~\cite{tretiakov2007, 
nagaosa2013d, bogdanov2020}. Their small lateral 
dimensions~\cite{boulle2016}, current-driven 
mobility~\cite{woo2016}, and potential compatibility with  
non-volatile magnetic technologies~\cite{fert2013, fert2017, 
song2020, back2020, zhang2020a, li2021a, zhang2023} have 
motivated extensive research on skyrmion-based information 
storage and processing. In thin films, their structure and 
metastability are determined by the competition among exchange, 
magnetic anisotropy, magnetostatic interactions, Zeeman energy, 
and, where present, the Dzyaloshinskii--Moriya interaction 
(DMI)~\cite{rohart2013a, buttner2018, bogdanov2020}.

Ferrimagnetic rare-earth transition-metal alloys are attractive 
skyrmion hosts because their antiferromagnetically coupled 
sublattices can support fast dynamics with a reduced transverse 
response near angular-momentum compensation~\cite{caretta2018, 
woo2018, hirata2019, kim2017b}. At the same time, a finite net 
magnetization away from magnetization compensation permits direct 
magnetic imaging and magnetotransport measurements as 
demonstrated in rare-earth transition-metal skyrmion 
systems~\cite{woo2018,chen2015a, chen2020}. At \SI{90}{\kelvin}, 
compact magnetic textures with characteristic radii of 
approximately \SI{40}{\nano\metre} were reported in an amorphous 
\SI{50}{\nano\metre}-thick DyCo$_3$ film using small-angle X-ray 
resonant magnetic scattering (SAXRMS), scanning transmission 
X-ray microscopy (STXM), and Hall measurements~\cite{chen2020}. 
The STXM measurements employed X-ray magnetic circular dichroism 
(XMCD) contrast to image the out-of-plane magnetization. 
Subsequent STXM measurements at \SI{26}{\kelvin}, combining XMCD 
and X-ray magnetic linear dichroism (XMLD) contrast, identified 
the domain walls of the isolated textures as N\'eel-type in 
projection~\cite{luo2023}. Although this observation supports a 
DMI with interfacial-type symmetry, the microscopic origin and 
depth dependence of the effective chiral interaction remain 
unresolved.

Studies of related amorphous rare-earth transition-metal alloys 
have identified both composition-gradient-induced bulk DMI and 
tunable interfacial DMI~\cite{kim2019, quessab2020}. Moreover, 
magnetostatic interactions can compete with DMI in 
finite-thickness films and magnetic multilayers, producing domain 
walls and skyrmions whose internal magnetization rotates  through 
the thickness~\cite{montoya2017, legrand2018, lemesh2018, 
liyanage2023}. The existing DyCo$_3$ measurements therefore 
determine the lateral size and projected wall type under their 
respective experimental conditions, but do not establish whether 
the N\'eel-like wall orientation is uniform throughout the 
\SI{50}{\nano\metre} magnetic layer or how magnetostatic and 
chiral interactions jointly organize its three-dimensional 
structure.

The terminology used for these textures requires care. In a film 
with perpendicular magnetic anisotropy, an isolated, 
approximately cylindrical reversed domain is traditionally termed 
a magnetic bubble~\cite{Malozemoff1979MagneticDW, bogatyrev2018}. 
Such bubbles and dipolar stabilized skyrmions can remain 
metastable even when DMI is weak or absent through the 
competition among exchange, perpendicular magnetic anisotropy, 
the Zeeman energy, and long-range dipolar 
interactions~\cite{montoya2017, bernand-mantel2018, heigl2021}.  
For a unit-vorticity texture with oppositely magnetized core and 
background, this winding gives $|Q|=1$, and the state is 
therefore topologically equivalent to a magnetic 
skyrmion~\cite{tretiakov2007, Malozemoff1979MagneticDW, 
heigl2021}. When no chiral interaction selects a unique rotation 
sense, the two opposite helicities can occur with the same energy 
in an otherwise symmetric system~\cite{montoya2017,heigl2021}.

A conventional type~2 bubble~\cite{odell1979, yao2019} contains 
two Bloch lines that divide the domain wall into segments with 
different local rotation senses~\cite{Malozemoff1979MagneticDW, 
hubert1998, heigl2021, schafer2021}. Their winding contributions 
cancel in the ideal two-dimensional description, giving 
$Q=0$~\cite{Malozemoff1979MagneticDW,heigl2021}. A type~2 state 
is therefore topologically trivial with respect to the 
two-dimensional skyrmion charge rather than a skyrmion in the 
strict sense. Type~1 bubbles and type~2 bubbles can coexist in 
dipolar magnetic systems. In Fe/Gd multilayers, for example, 
their formation depends on the chirality of the parent stripe 
domains, applied magnetic field, temperature, and the magnetic 
preparation pathway~\cite{heigl2021,titze2025}.

Despite their different in-plane wall structures and topology, 
type~1 and type~2 bubbles can possess similar out-of-plane 
magnetization profiles and comparable core radii. Measurements 
dominated by the thickness-integrated out-of-plane component can 
therefore identify an isolated reversed domain without 
determining whether its wall winds continuously or contains Bloch 
lines. In-plane-sensitive measurements are required to 
distinguish these states and to determine whether an observed 
magnetic bubble carries non-zero topological charge.

Here, we investigate the internal structure and metastability of 
magnetic bubbles in a \SI{50}{\nano\metre}-thick DyCo$_3$ film 
using micromagnetic simulations motivated by the experimental 
system of Ref.~\cite{chen2020}. 
Section~\ref{sec:micromagnetic_methods} introduces the 
micromagnetic model, the numerical methods and the analysis 
procedures. In 
Sec.~\ref{sec:topologocally-distinct-bubble-states}, we compare 
two bubble configurations at zero DMI that are relaxed from 
different initial states: a continuously wound type~1 bubble and 
a Bloch-line-containing type~2 bubble. We compare them in terms 
of energy, in-plane wall structure and layer-resolved topological 
charge. For the type~1 state, 
Sec.~\ref{sec:depth-dependent-structure-at-zero-DMI} fits an 
analytical skyrmion profile layer by layer to quantify how the 
radius, domain-wall width and helicity vary through the film 
thickness. Section~\ref{sec:D-sweep} introduces an effective 
interfacial-type, $C_{nv}$-symmetric DMI and examines how it 
modifies this three-dimensional wall structure. To cover a 
broader range of material parameters, 
Secs.~\ref{sec:classification-of-relaxed-states} and 
\ref{sec:fitted-radius-wall-width-helicity} employ a reduced 
model with a single cell through the thickness, in which $D$ and 
$K_\mathrm{eff}$ are varied systematically. The relaxed textures 
are classified with an unsupervised machine-learning procedure, 
and the structural parameters of the isolated states are obtained 
from analytical profile fitting. In 
Sec.~\ref{sec:comparison-with-experiment}, we compare the 
resulting length scales with the experimentally observed skyrmion 
radii. Finally, Sec.~\ref{sec:simulated-imaging-contrast} uses 
\texttt{mag2exp}~\cite{holt2025}, a Python package within the 
Ubermag ecosystem that generates virtual experimental signals 
from micromagnetic magnetization fields, to simulate X-ray 
microscopy, LTEM and MFM contrast and to assess which of these 
techniques can distinguish the two bubble types. 
Section~\ref{sec:conclusions} summarises the conclusions.

\section{Micromagnetic model and numerical methods}
\label{sec:micromagnetic_methods}

\subsection{Effective micromagnetic model and material parameters}

We model the magnetic DyCo$_3$ layer as a square film with 
lateral dimensions \SI{1}{\micro\metre} $\times$ 
\SI{1}{\micro\metre} and a thickness of \SI{50}{\nano\metre}. The 
geometry is motivated by the experimentally investigated 
Ta/DyCo$_3$/Si$_3$N$_4$ heterostructure \cite{chen2020}. Only the 
DyCo$_3$ layer is included as a magnetic region in the 
simulations; the Ta capping layer and Si$_3$N$_4$ substrate 
provide the structural context of the experimental system. The 
ferrimagnetic film is described by a single effective 
magnetization field,
\begin{equation}
\bm{M}(\bm{r})=M_s\bm{m}(\bm{r})
	\qquad
	|\bm{m}|=1,
\end{equation}
where $M_s$ is the net saturation magnetization and $\bm{m}$ is 
the normalized magnetization field. Thus, the Dy and Co magnetic
contributions are not treated as separate sublattices; instead, 
their combined ferrimagnetic response is represented through the 
net magnetization. This continuum description follows the standard
micromagnetic approximation~\cite{aharoni2001}.

The total micromagnetic energy is
\begin{equation}
	\begin{split}
		E[\bm{m}] = \int_V \Big[
		&A|\nabla\bm{m}|^2
		-K_\mathrm{u}(\bm{m}\cdot\hat{\bm z})^2 \\
		&+D\left[
		(\bm{m}\cdot\nabla)m_z
		-m_z(\nabla\cdot\bm{m})
		\right] \\
		&-\mu_0M_\mathrm{s}\bm{m}\cdot\bm{H}_{\mathrm{ext}}
		-\frac{\mu_0M_s}{2}
		\bm{m}\cdot\bm{H}_{\mathrm d}
		\Big]\,\mathrm{d}V ,
	\end{split}
	\label{eq:energy}
\end{equation}
where $A$ is the exchange stiffness, $K_\mathrm{u}$ is the 
intrinsic perpendicular uniaxial anisotropy constant, 
$\bm{H}_{\mathrm{ext}}$ is the externally applied magnetic field, 
and $\bm{H}_{\mathrm d}$ is the self-consistently calculated 
demagnetising field.

The applied field is oriented along the negative $z$ direction, 
\(\mu_0H_z=\SI{-0.110}{\tesla},\) corresponding to the field at 
which isolated skyrmions were observed in the experiment at 
\SI{90}{\kelvin}~\cite{chen2020}.

The DMI contribution in Eq.~\eqref{eq:energy} has 
interfacial-type symmetry, with the inversion-symmetry-breaking 
axis along $\hat{\bm z}$. The anisotropy constant $K_\mathrm{u}$ 
entering Eq.~\eqref{eq:energy} is the intrinsic uniaxial 
anisotropy and is the quantity supplied directly to the 
micromagnetic simulations. For a perpendicularly magnetized thin 
film, it is useful to express the balance between this intrinsic 
anisotropy and the demagnetising, or shape-anisotropy, 
contribution through the effective anisotropy~\cite{aharoni2001, 
johnson1996a, hubert1998, rohart2013a, schafer2021}.
\begin{equation}
	K_{\mathrm{eff}}
	=
	K_\mathrm{u}-\frac{\mu_0M_\mathrm{s}^2}{2},
	\label{eq:keff}
\end{equation}
Positive $K_{\mathrm{eff}}$ corresponds to a net 
perpendicular-anisotropy regime, whereas negative 
$K_{\mathrm{eff}}$ indicates that the demagnetising contribution 
favors an in-plane magnetization. Throughout the simulations, 
$K_\mathrm{u}$ is used as the input parameter, while the 
material-parameter dependence is presented in terms of 
$K_{\mathrm{eff}}$.

The fixed and varied material parameters are summarized in 
Table~\ref{tab:parameters}. The saturation magnetization is set 
to $M_\mathrm{s}=\SI{4.2e5}{\ampere\per\metre}$ to represent the 
DyCo$_3$ system under the experimental conditions at 
\SI{90}{\kelvin} \cite{chen2020}. The exchange stiffness is held 
fixed, whereas $K_\mathrm{u}$ and $D$ are treated as control 
parameters.

\begin{table}[t]
	\caption{Material and simulation parameters used for the
		DyCo$_3$ film.}
	\label{tab:parameters}
	\begin{ruledtabular}
		\begin{tabular}{lcc}
			Parameter & Symbol & Value \\
			\hline

			Exchange stiffness
			& $A$
			& \SI{6e-12}{\joule\per\metre} \\

			Saturation magnetization
			& $M_\mathrm{s}$
			& \SI{4.2e5}{\ampere\per\metre} \\

			Applied flux density
			& $\mu_0H_z$
			& \SI{-0.110}{\tesla} \\

			\raisebox{\height}{Intrinsic anisotropy}
			& \raisebox{\height}{$K_\mathrm{u}$}
			& \shortstack[c]{
				\SI{1.68e5}{\joule\per\metre\cubed} \\
				\SIrange[range-units=single,range-phrase={--}]
				{0}{2.0e5}{\joule\per\metre\cubed}
			} \\

			Interfacial-type DMI
			& $D$
			& \SIrange[range-units=single,range-phrase={--}]
			{0}{1.0}{\milli\joule\per\metre\squared} \\

			Gilbert damping in MuMax3
			& $\alpha$
			& 0.01 \\
		\end{tabular}
	\end{ruledtabular}
\end{table}

\subsection{Numerical implementation and discretization}

All micromagnetic simulations in this work were performed using 
the Object-Oriented MicroMagnetic Framework 
(OOMMF)~\cite{donahue1999} and the GPU-accelerated MuMax$^3$ 
code~\cite{vansteenkiste2014}, driven through the Ubermag Python 
interface~\cite{beg2017b, beg2022, fangohr2024}.

For the depth-resolved calculations, the 
\SI{1}{\micro\metre}$\times$\SI{1}{\micro\metre} 
$\times$\SI{50}{\nano\metre} magnetic region is discretized into 
$1000\times1000\times10$ cells of size 
\SI{1}{\nano\metre}$\times$\SI{1}{\nano\metre} 
$\times$\SI{5}{\nano\metre}. The ten computational layers resolve 
the variation of the magnetization and derived quantities through 
the film thickness, in particular the depth-dependent helicity.

For the wider material-parameter sweep, the same lateral 
dimensions and in-plane cell size are retained, but the complete 
\SI{50}{\nano\metre} thickness is represented by a single 
computational cell. The corresponding mesh therefore contains 
$1000\times1000\times1$ cells of size 
\SI{1}{\nano\metre}$\times$\SI{1}{\nano\metre} 
$\times$\SI{50}{\nano\metre}. This reduced model constrains the 
magnetization to be uniform through the thickness and 
consequently cannot reproduce the depth-dependent helicity or the 
three-dimensional domain-wall structure obtained with the 
ten-layer model. It is used instead to explore the relaxed 
magnetic states and approximate in-plane length scales over a 
substantially larger material-parameter space.

For the parameters listed in Table~\ref{tab:parameters}, the 
magnetostatic exchange length is \(\ell_{\mathrm{ex}} = 
\sqrt{\frac{2A}{\mu_0M_\mathrm{s}^2}} \simeq 	
\SI{7.3}{\nano\metre}\). The in-plane cell size of 
\SI{1}{\nano\metre} is therefore substantially smaller than 
$\ell_{\mathrm{ex}}$.

\subsection{Initial states, energy minimization, and topology}

For the zero-DMI depth-resolved calculations, the uniaxial 
anisotropy is set to 
\(K_\mathrm{u}=\SI{1.68e5}{\joule\per\metre\cubed}\) 
corresponding to \(K_{\mathrm{eff}} \simeq 
\SI{57}{\kilo\joule\per\metre\cubed}\) according to 
Eq.~\eqref{eq:keff}.

The type~1 and type~2 bubbles are accessed from two different 
initial magnetization configurations. The type~1 state is 
initialized using the analytical skyrmion ansatz defined in
Eqs.~\eqref{eq:ansatz}--\eqref{eq:radial_profile}, with vorticity
$m=1$, Bloch helicity \(\gamma=\frac{\pi}{2}\), initial radius 
\(R=\SI{50}{\nano\metre}\) and domain-wall width \( 
w=\SI{10}{\nano\metre}\). The polarity is chosen such that the 
skyrmion core is magnetized along $+\hat{\bm z}$ and the 
surrounding background along $-\hat{\bm z}$.

The type~2 state is instead initialized from a cylindrical 
reversed domain of radius \SI{50}{\nano\metre}. The initial 
magnetization is \(\bm{m}=+\hat{\bm z}\) inside the circular 
region and \(\bm{m}=-\hat{\bm z}\) in the surrounding film. The 
cylindrical seed therefore imposes no in-plane winding of the 
domain-wall magnetization.

Relaxation from the skyrmion and cylindrical ansatz yields two distinct locally stable configurations, referred to here as the type~1 and type~2 bubbles, respectively. The purpose of this relaxation procedure is to identify and characterise metastable magnetic configurations supported by the chosen material parameters and applied field. It does not model the dynamical nucleation of these states from a uniformly saturated configuration during an experimental field sweep. These simulations were performed using OOMMF~\cite{donahue1999} embedded in ubermag~\cite{beg2017b, beg2022, fangohr2024}.

The topological charge~\cite{tretiakov2007, nagaosa2013d} is evaluated independently on each $xy$ plane
according to
\begin{equation}
	Q
	=
	\frac{1}{4\pi}
	\iint
	\bm{m}\cdot
	\left(
	\frac{\partial\bm{m}}{\partial x}
	\times
	\frac{\partial\bm{m}}{\partial y}
	\right)
	\,\mathrm{d}x\,\mathrm{d}y .
	\label{eq:topological_charge}
\end{equation}
Evaluating Eq.~\eqref{eq:topological_charge} independently at 
different positions through the film gives the layer-resolved 
quantity $Q$, as shown in Fig.~\ref{fig:q_depth}. For the relaxed 
configurations considered here, $Q$ is used to quantify the 
topological distinction between the continuously wound type~1 
bubble and the segmented type~2 state. The Bloch-line-like 
discontinuities of the type~2 wall are identified from the 
in-plane magnetization structure; the topological charge provides 
a complementary quantitative measure of the resulting change in 
azimuthal winding.

\subsection{Extraction of radius, wall width, and helicity}
\label{sec:profile_fitting}

The structural parameters of the approximately axisymmetric 
type~1 bubble are obtained by fitting an analytical skyrmion 
profile independently in each computational layer. The type~2 
state is not fitted using this ansatz because the Bloch-line-like 
interruptions of its domain wall break the assumed azimuthal 
symmetry.

The analytical profile is based on the skyrmion 
parametrization~\cite{bogdanov1994, wang2018a, nagaosa2013d, 
buttner2018}.
\begin{equation}
	\bm{m}(\rho,\phi)=
	\begin{pmatrix}
		-\cos(\phi+\gamma)\sin\theta(\rho)\\
		-\sin(\phi+\gamma)\sin\theta(\rho)\\
		-\cos\theta(\rho)
	\end{pmatrix},
	\label{eq:ansatz}
\end{equation}
where \(\rho=\sqrt{x^2+y^2}\) and \(\phi=\arctan(y,x)\). The 
vorticity is fixed to $m=1$. With the polarity convention adopted 
here, $p=-1$ corresponds to a core magnetized along $+\hat{\bm 
z}$ and a surrounding background  along $-\hat{\bm z}$.

The parameter $\gamma$ denotes the helicity. With the convention 
in Eq.~\eqref{eq:ansatz}, $\gamma=0$ and $\gamma=\pi$ correspond 
to the two N\'eel chiralities, whereas $\gamma=\pm\pi/2$ 
correspond to the two Bloch chiralities. Intermediate values 
describe mixed Bloch--N\'eel wall configurations.

The radial dependence of the polar angle is described by~\cite{wang2018a}
\begin{equation}
	\theta(\rho)
	=
	2\arctan
	\left[
	\frac{\sinh(R/w)}
	{\sinh(\rho/w)}
	\right],
	\label{eq:radial_profile}
\end{equation}
where $R$ is the radius at which $\theta(R)=\pi/2$ and the 
magnetization is entirely in the film plane, while $w$ sets the 
characteristic domain-wall width.

The fitting is performed on magnetization line scans through the  
texture center along $y=0$. Along this line, $\rho=|x|$, while 
$\phi=0$ for $x>0$ and $\phi=\pi$ for $x<0$. 
Equation~\eqref{eq:ansatz} therefore reduces to
\begin{equation}
	\begin{aligned}
		m_x(x) &= \mp \sin\theta(|x|)\cos\gamma,\\
		m_y(x) &= \mp \sin\theta(|x|)\sin\gamma,\\
		m_z(x) &= -\cos\theta(|x|).
	\end{aligned}
	\label{eq:linescan}
\end{equation}
where the upper and lower signs apply for $x>0$ and $x<0$, 
respectively. The magnetization components are fitted to 
determine $R$, $w$, and $\gamma$ independently in each 
computational layer.

\subsection{Depth-resolved DMI sweep}

To determine how the effective interfacial-type DMI modifies the 
three-dimensional type~1 configuration, $D$ is varied from 0 to 
\SI{1}{\milli\joule\per\metre\squared} in 20 equally spaced 
steps, while \(K_\mathrm{u}=\SI{1.68e5}{\joule\per\metre\cubed}\) 
is held fixed.

Each value of $D$ is simulated independently using the same 
analytical Bloch-skyrmion initial condition, 
\(\gamma=\frac{\pi}{2}, \, R=\SI{50}{\nano\metre}, \, 
w=\SI{10}{\nano\metre}\). Following energy minimization, the 
analytical profile in 
Eqs.~\eqref{eq:ansatz}--\eqref{eq:radial_profile} is fitted 
independently to each of the ten computational layers, yielding 
$R(z)$, $w(z)$, and $\gamma(z)$ for every value of $D$. These 
simulations were performed using OOMMF~\cite{donahue1999} 
embedded in ubermag~\cite{beg2017b, beg2022, fangohr2024}.

\subsection{Reduced material-parameter sweep and texture classification}

A broader material-parameter sweep is performed using the reduced 
single-cell MuMax3 model. The exchange stiffness, saturation 
magnetization, and applied field are kept fixed at the values in 
Table~\ref{tab:parameters}, while $K_\mathrm{u}$ is varied from 
\SI{0}{\kilo\joule\per\metre\cubed} to 
\SI{200}{\kilo\joule\per\metre\cubed} and $D$ from 0 to 
\SI{1}{\milli\joule\per\metre\squared}. The resulting 
$50\times50$ grid contains 2500 independently relaxed 
configurations, each initialized from the same Bloch-type 
skyrmion with $\gamma=\pi/2$, $R=\SI{50}{\nano\metre}$, and 
$w=\SI{10}{\nano\metre}$. Although $K_\mathrm{u}$ is supplied 
directly to the solver, the results are presented in terms of 
$K_{\mathrm{eff}}$. Because the reduced model contains only one 
computational cell through the film thickness, it does not 
resolve the depth-dependent structure obtained with the ten-layer 
model.

The relaxed states are organized using an unsupervised 
convolutional autoencoder, following the general classification 
strategy of Ref.~\cite{pathak2024}. For each configuration, the 
central $800\times800$ region of the $m_x$ component is extracted 
and standardized. The autoencoder compresses each image to a 
12-dimensional latent representation and is trained for 30 epochs 
using the Adam optimizer with a mean-squared reconstruction loss. 
The model with the lowest validation loss is retained for the 
subsequent classification.

The latent representations are standardized feature-wise and 
clustered using a full-covariance Gaussian mixture model. Models 
containing two to five components are compared using the Bayesian 
information criterion, which selects five clusters. Physical 
labels are assigned subsequently by inspecting representative 
configurations using all three magnetization components. The 
resulting groups correspond to in-plane-dominated and extended 
multidomain states, together with three isolated-skyrmion classes 
having predominantly Bloch-like, mixed Bloch--N\'eel, and 
predominantly N\'eel-like wall character.

\subsection{Simulated imaging contrast}

To assess how the two zero-DMI bubble states could appear in 
magnetic imaging experiments, synthetic measurement contrast was 
calculated from the same relaxed type~1 and type~2 magnetization 
fields using \texttt{mag2exp}~\cite{holt2025}. The underlying 
magnetic configurations were kept fixed so that differences 
between the simulated images arise solely from the measurement 
response.

For the X-ray microscopy calculations, we first considered normal 
incidence, with the beam propagating along the film normal, 
providing a projected $M_z$-sensitive reference contrast. Since 
type~1 and type~2 bubbles can exhibit closely similar projected 
out-of-plane magnetization profiles while differing substantially 
in their in-plane domain-wall structure, we additionally 
considered tilted viewing geometries. XMCD-based X-ray microscopy 
is sensitive to the magnetization component projected onto the 
beam direction, so tilting the sample provides access to an 
in-plane contribution that is absent at normal incidence. Such 
geometries have previously been employed to resolve domain-wall 
spin structures and non-collinear magnetic 
textures~\cite{stein2013,streubel2015a,metternich2025}.

We therefore considered opposite viewing directions tilted by 
$\pm30^\circ$ in the $xz$ plane, corresponding to rotations about 
the $y$ axis, with 
$\hat{\bm{k}}_{\pm}=(\pm\sin30^\circ,\,0,\,\cos30^\circ)$. For 
each viewing direction, the corresponding X-ray image was 
calculated and the tilted-beam response was characterized by the 
differential contrast $\Delta I_{30}=I(+30^\circ)-I(-30^\circ)$. 
A two-dimensional Gaussian with a full width at half maximum of 
\SI{50}{\nano\metre} was used to account for finite spatial 
resolution.

LTEM Fresnel images were calculated for an electron beam 
propagating normal to the film. The magnetic phase was obtained 
using $k_{c,x}=k_{c,y}=0.1$ for the Tikhonov regularization,  
followed by defocus propagation at an accelerating voltage of 
\SI{300}{\kilo\volt} and a defocus of \SI{-0.4}{\milli\metre}. 
The same microscope parameters were used for both magnetic states.

For the MFM calculation, the stray field was evaluated in an air 
region above the magnetic film. The phase shift was sampled at a 
lift height of \SI{30}{\nano\metre}, using an effective tip 
dipole moment oriented along $z$, 
$\bm{m}_{\mathrm{tip}}=(0,0,10^{-16})\,\mathrm{A\,m^2}$, a 
cantilever quality factor $Q=650$, and a spring constant 
$k=\SI{3}{\newton\per\metre}$. The calculated phase-shift maps 
were subsequently convolved with a Gaussian having a 
\SI{30}{\nano\metre} full width at half maximum to represent the 
finite tip resolution.

\section{Results}
\label{sec:results}

\subsection{Topologically distinct bubble states at zero DMI}
\label{sec:topologocally-distinct-bubble-states}

\begin{figure}[htb!]
	\includegraphics[width=\columnwidth]{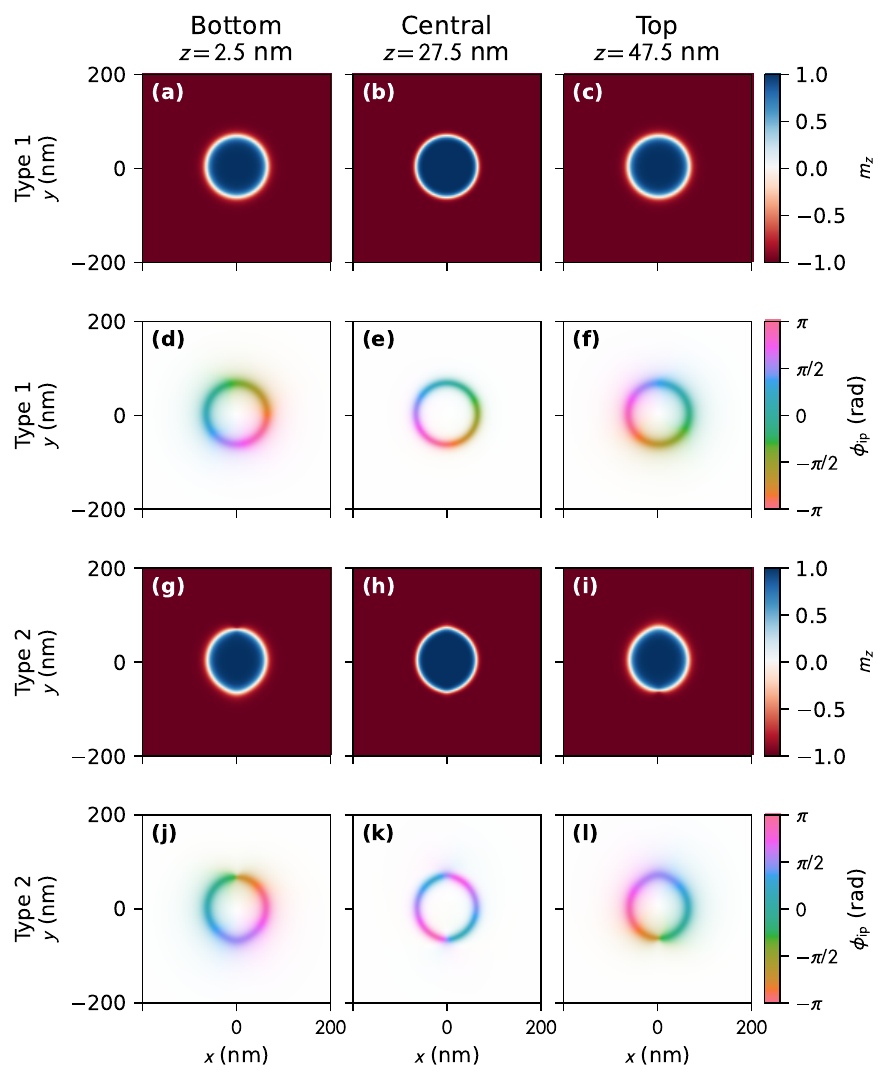}
	\caption{Depth-resolved magnetization of the relaxed type~1 
	and type~2 bubbles at $D=0$ at three depths through the 
	DyCo$_3$ film. \textbf{(a)--(c)} Out-of-plane magnetization 
	$m_z$ of the type~1 bubble and \textbf{(d)--(f)} the 
	corresponding in-plane magnetization angle 
	$\phi_{\mathrm{ip}}=\arctan(m_y,m_x)$, with the color 	
	intensity weighted by $|\bm m_{\parallel}|$. 
	\textbf{(g)--(i)} $m_z$ and	\textbf{(j)--(l)} 
	$\phi_{\mathrm{ip}}$ for the type~2 bubble. The two 	
	configurations have closely similar out-of-plane profiles, 
	whereas their in-plane wall structures differ: the type~1 
	bubble exhibits a smooth continuous winding, while the type~2 
	state contains localized Bloch-line-like interruptions.}
	\label{fig:bubble_types}
\end{figure}

Figure~\ref{fig:bubble_types} shows the two relaxed magnetic 
configurations obtained at $D=0$, at three representative depths 
through the \SI{50}{\nano\metre} film: close to the bottom 
surface ($z=\SI{2.5}{\nano\metre}$), in a central layer 
($z=\SI{27.5}{\nano\metre}$), and close to the top surface 
($z=\SI{47.5}{\nano\metre}$). Despite being reached from 
different initial magnetization ansätze, the two states have very 
similar out-of-plane magnetization profiles. In both cases, a 
core magnetized along $+\hat{\bm z}$ is surrounded by a 
background magnetized along $-\hat{\bm z}$, and the lateral size 
of the reversed core changes little through the film thickness.

Figs.~\ref{fig:bubble_types}(a)--\ref{fig:bubble_types}(c) show 
the out-of-plane magnetization of the type~1 state. The 
corresponding in-plane magnetization angle, 
$\phi_{\mathrm{ip}}=\arctan(m_y,m_x)$, is shown in 
Figs.~\ref{fig:bubble_types}(d)--\ref{fig:bubble_types}(f), with 
the color intensity weighted by the magnitude of the in-plane 
magnetization \footnote{The HUSL color space is used to represent 
the in-plane magnetization angle because it provides a nearly 
perceptually uniform hue wheel at fixed lightness and saturation. 
Thus, changes in hue primarily reflect changes in the azimuthal 
magnetization direction, without introducing strong artificial 
variations in perceived brightness between different 
orientations.} $|\bm m_{\parallel}|\,=\,\sqrt{m^2_x + m^2_y}$. 
The wall exhibits a smooth and continuous azimuthal evolution of 
$\phi_{\mathrm{ip}}$ at each depth, as expected for a 
continuously wound type~1 configuration. The angular pattern is 
shifted between the bottom and top layers, indicating that the 
orientation of the in-plane wall magnetization, and hence the 
helicity, varies through the film thickness.

The type~2 bubble has a closely similar out-of-plane 
magnetization profile as shown in 
Figs.~\ref{fig:bubble_types}(g)--\ref{fig:bubble_types}(i). A 
clear difference appears, however, in the in-plane angle maps  
shown in 
Figs.~\ref{fig:bubble_types}(j)--\ref{fig:bubble_types}(l). 
Instead of the smooth azimuthal winding observed for the type~1 
bubble, the type~2 wall contains localized interruptions at which 
the direction of the in-plane magnetization changes abruptly. 
These features divide the wall into segments with different local 
winding character and are consistent with Bloch-line-like 
defects. The distinction between the two states is therefore 
encoded primarily in the in-plane domain-wall structure rather 
than in their projected out-of-plane magnetization.

The two relaxed bubble configurations also differ in their 
energetic position relative to the uniform ferromagnetic state. 
At $D=0$, the uniform state has the lowest total energy, while 
the type~1 and type~2 bubbles lie higher by 
$2.54\times10^{-19}$~J and $3.74\times10^{-18}$~J, respectively. 
The continuously wound type~1 state is therefore energetically 
favored over the type~2 configuration. Together with the 
persistence of both states following energy minimization, this 
ordering is consistent with their interpretation as distinct 
metastable configurations. This comparison establishes their 
metastability under the present conditions but does not address 
their experimental nucleation pathway.

\begin{table}[htb]
	\caption{Total energies of the relaxed uniform ferromagnetic, 
	type~1, and type~2 configurations at $D=0$. The excess energy 
	is given relative to the uniform ferromagnetic state.}
	\label{tab:supp-energies}
	\begin{ruledtabular}
		\begin{tabular}{lcc}
			Configuration & $E$ (J) & $E-E_{\mathrm{FM}}$ (J) \\
			\hline
			FM     & $2.562445\times10^{-15}$ & $0$ \\
			Type~1 & $2.562700\times10^{-15}$ & $2.541\times10^{-19}$ \\
			Type~2 & $2.566182\times10^{-15}$ & $3.737\times10^{-18}$
		\end{tabular}
	\end{ruledtabular}
\end{table}

\begin{figure}[htb!]
	\centering
	\includegraphics[width=\columnwidth]{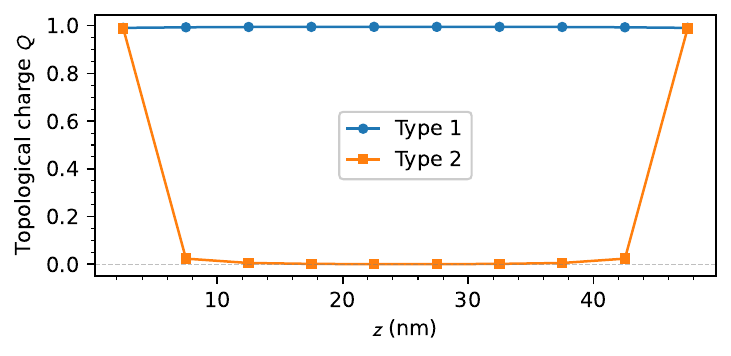}
	\caption{Layer-resolved topological charge $Q$ as a function 
	of depth for the relaxed type~1 and type~2 bubbles at $D=0$. 
	The type~1 bubble maintains $Q\simeq1$ throughout the film 
	thickness. For the type~2 bubble, $Q$ is close to zero over 
	most of the film interior but rises sharply in the two 
	outermost computational layers.}
	\label{fig:q_depth}
\end{figure}

The distinction between the two wall configurations is further 
quantified by calculating the topological charge $Q$ using 
Eq.~\eqref{eq:topological_charge} independently in each 
computational layer. Figure~\ref{fig:q_depth} shows the resulting 
values as a function of depth. For the type~1 bubble, $Q$ remains 
close to unity throughout the film thickness, consistent with the 
continuous azimuthal winding of the in-plane magnetization shown 
in Fig.~\ref{fig:bubble_types}(d)--(f). In contrast, the type~2 
state has $Q\simeq0$ over most of the film interior. This 
behavior is consistent with the segmented domain-wall structure 
observed in Fig.~\ref{fig:bubble_types}(j)--(l), for which 
contributions from regions with different local winding largely 
cancel. In the two outermost computational layers, however, $Q$ 
rises sharply towards unity, indicating a substantial change in 
the layer-resolved winding close to the film surfaces.

\begin{figure}[h]
	\centering
	\includegraphics[width=\columnwidth]{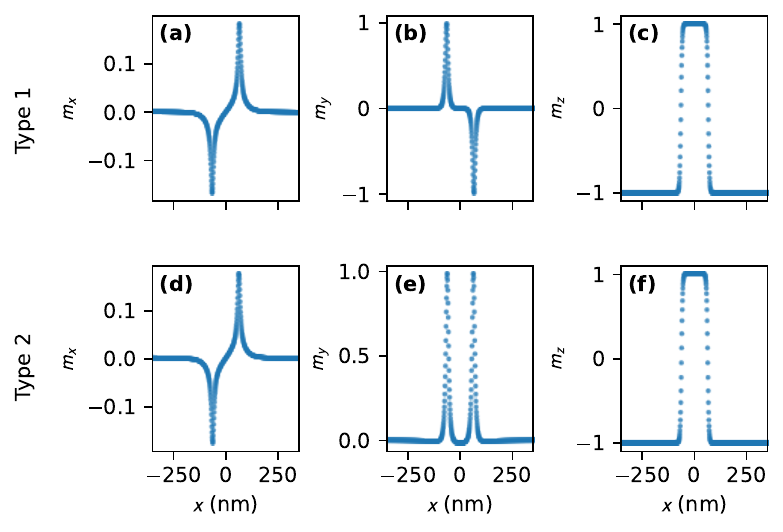}
	\caption{Magnetization components along the $x$ direction  
	through a central computational layer of the relaxed type~1 
	and type~2 bubbles at $D=0$.\textbf{(a)--(c)} Components 
	$m_x$, $m_y$, and $m_z$, respectively, for the type~1 bubble; 
	\textbf{(d)--(f)} corresponding components for the type~2 
	bubble. The $m_x$ and $m_z$ profiles are closely similar for 
	the two	configurations, whereas $m_y$ shows a pronounced 
	difference: it changes sign between the two wall 
	intersections for the type~1 bubble but retains	the same 
	sign for the type~2 bubble.}
	\label{fig:linescan_comparison}
\end{figure}

The difference between the two wall configurations can be 
examined further through the individual magnetization components. 
Figure~\ref{fig:linescan_comparison} shows line scans along the 
$x$ direction through a central computational layer for the 
type~1 and type~2 bubbles. The $m_x$ and $m_z$ profiles are 
closely similar in the two configurations 
[Figs.~\ref{fig:linescan_comparison}(a),(c),(d),(f)], consistent 
with their comparable lateral dimensions and out-of-plane 
magnetization profiles.

A pronounced difference is observed in the in-plane component 
$m_y$. For the type~1 bubble, $m_y$ changes sign between the two 
intersections of the scan with the domain wall, as shown  in 
Fig.~\ref{fig:linescan_comparison}(b), whereas in the type~2 
bubble it retains the same sign at both intersections as shown 
in  Fig.~\ref{fig:linescan_comparison}(e). This difference 
reflects the distinct organization of the in-plane magnetization 
within the domain wall. Although the one-dimensional profiles do 
not independently determine the topology of the textures, they 
are consistent with the continuous azimuthal winding of the 
type~1 bubble and the segmented wall structure of the type~2 
bubble established from the in-plane angle maps 
(Fig.~\ref{fig:bubble_types}) and the layer-resolved topological 
charge (Fig.~\ref{fig:q_depth}).

\subsection{Depth-dependent structure of the type~1 bubble at zero DMI}
\label{sec:depth-dependent-structure-at-zero-DMI}

Having established the topological distinction between the two 
zero-DMI bubble states, we focus on the continuously wound type~1 
configuration. The type~2 bubble is not analyzed using the 
axisymmetric skyrmion ansatz because the Bloch-line-like 
interruptions of its domain wall violate the assumed continuous 
azimuthal winding.

\begin{figure}[htb!]
	\centering
	\includegraphics[width=\columnwidth]{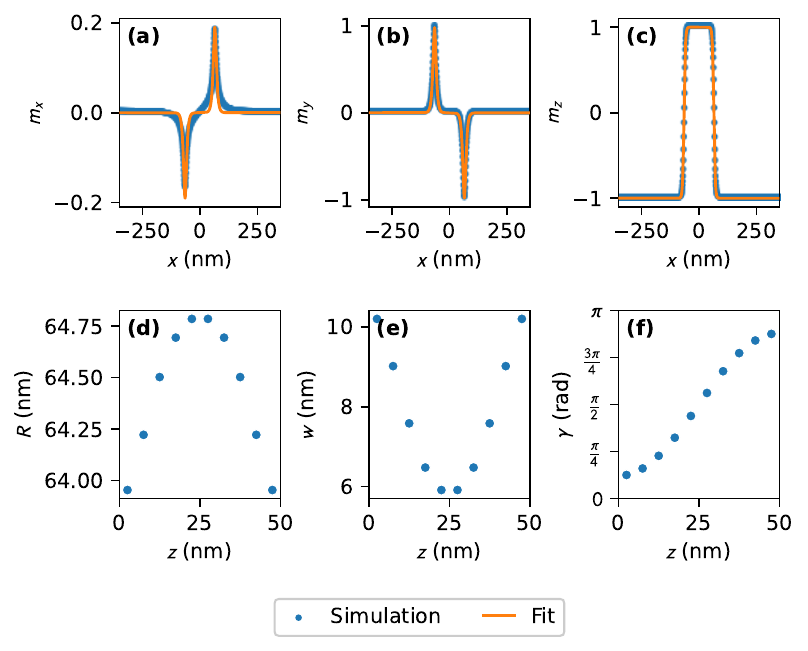}
	\caption{Analytical-profile fit and depth-dependent 
	structural parameters of the type~1 bubble at $D=0$. 
	\textbf{(a)--(c)} magnetization components $m_x$, $m_y$, and 
	$m_z$ along the	$x$ axis in the central computational layer 
	at $z=\SI{22.5}{\nano\metre}$. The blue markers represent the 
	micromagnetic simulation and solid lines the fitted 
	analytical skyrmion	profile. \textbf{(d)--(f)} Fitted 
	skyrmion radius $R$, domain-wall width $w$, and helicity 
	$\gamma$ (labeled in multiples of $\pi$), respectively, as 
	functions of depth through the	\SI{50}{\nano\metre} film. 
	Even without DMI, $\gamma$ varies smoothly through the film 
	thickness due to the depth-dependent demagnetizing field, 
	rotating by approximately $3\pi/4$ from bottom to top.}
	\label{fig:zero_dmi_profile}
\end{figure}

Figure~\ref{fig:zero_dmi_profile}(a)--(c) shows the magnetization 
line scan at the central layer ($z=\SI{22.5}{\nano\metre}$), 
together with the best-fit analytical profile. Panels~(a)--(c) 
show the simulated components $m_x$, $m_y$, and $m_z$ extracted 
from the simulation (blue markers), along with the analytical 
profiles obtained from 
Eqs.~\eqref{eq:ansatz}--\eqref{eq:linescan} using the best-fit 
parameters $(R,w,\gamma)$ (orange solid lines). The analytical 
profile reproduces the main features of the simulated texture, 
although a small deviation is visible in $m_x$. At zero DMI, the 
type~1 bubble has a three-dimensional magnetostatic structure. 
The domain wall is predominantly Bloch-like in the film interior, 
while the stray field introduces a radial N\'eel component that 
varies through the film thickness~\cite{komineas2023}. This 
depth-dependent structure is not fully captured by the analytical 
profile, which assumes a constant helicity. The difference is 
particularly visible in $m_x$ because this component is small 
near the central layer. Nevertheless, the good agreement obtained 
for $m_y$ and $m_z$, together with the main features of $m_x$, 
shows that the ansatz provides an adequate description of the 
simulated texture. In particular, the nonzero $m_y$ component in 
Fig.~\ref{fig:zero_dmi_profile}(b) is reproduced well, supporting 
the extraction of the helicity $\gamma$ from the fit.

The fit is subsequently performed independently in each of the 
ten computational layers. The resulting radius $R$, domain-wall 
width $w$, and helicity $\gamma$ are shown in 
Fig.~\ref{fig:zero_dmi_profile}(d)--(f). The radius remains 
between approximately \SI{64}{\nano\metre} and 
\SI{65}{\nano\metre}, varying by less than \SI{1}{\nano\metre} 
through the film, as shown in Fig.~\ref{fig:zero_dmi_profile}(d). 
This indicates that the bubble forms an almost cylindrical tube 
through the film, with no clear radial tapering at the surfaces. 
The domain-wall width $w$, shown in 
Fig.~\ref{fig:zero_dmi_profile}(e),  also varies only slightly 
with depth. The small modulation arises because the demagnetizing 
field is depth-dependent: near the film surfaces the 
perpendicular magnetization generates magnetic surface charges 
whose stray field slightly modifies the effective anisotropy and 
hence the wall width, while deep in the film interior this 
surface effect is screened. The strongest depth dependence occurs 
in the helicity, as shown in Fig.~\ref{fig:zero_dmi_profile}(f). 
Despite $D=0$, $\gamma$ varies smoothly across the film and 
changes by approximately $3\pi/4$ between the two surfaces. The 
wall is more Bloch-like in the interior and acquires an 
increasing radial component towards the surfaces.

\subsection{Evolution of the type~1 bubble with interfacial DMI}
\label{sec:D-sweep}

\begin{figure}[htb!]
	\centering
	\includegraphics[width=\columnwidth]{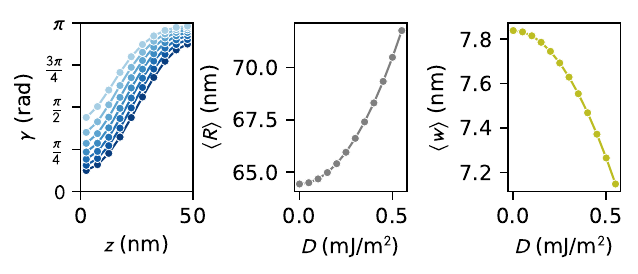}
	\caption{Evolution of skyrmion parameters with DMI strength.
	\textbf{(a)}~Helicity profile $\gamma(z)$ for selected values 
	of $D$. The	color gradient denotes increasing DMI strength, 
	with dark blue corresponding to \(D=0\) and progressively 
	lighter shades to increasing \(D\). With increasing \(D\), 
	the helicity variation across the film 	evolves towards a 
	hybrid skyrmion tube with a smaller depth-dependent helicity 
	span.
	\textbf{(b)}~Layer-averaged radius $\langle R \rangle$ versus 
	$D$; the fitted radius changes systematically as DMI is 
	increased.
	\textbf{(c)}~Layer-averaged domain-wall width $\langle w \rangle$ versus $D$; the wall narrows as DMI is increased.}
	\label{fig:dmi_sweep}
\end{figure}

The zero-DMI state provides a reference for examining how an 
effective interfacial DMI modifies the three-dimensional wall 
structure. We therefore increase $D$ while keeping 
$K_\mathrm{u}=1.68\times10^{5}\,\mathrm{J\,m^{-3}}$ fixed and 
determine the fitted parameters independently in each 
computational layer. Figure~\ref{fig:dmi_sweep}(a) shows the 
resulting helicity profiles for representative DMI strengths. At 
$D=0$, the helicity already varies continuously through the film 
thickness, as shown in Fig.~\ref{fig:zero_dmi_profile}(f). With 
increasing positive $D$, the entire $\gamma(z)$ profile shifts 
progressively towards $\gamma=\pi$, corresponding to the N\'eel 
chirality favored by the sign convention adopted here. 
Importantly, the through-thickness variation remains visible 
throughout this evolution, showing that the DMI acts on an 
already depth-dependent wall structure rather than simply 
replacing it with a uniform N\'eel wall.

The accompanying changes in the skyrmion dimensions are shown in 
Figs.~\ref{fig:dmi_sweep}(b) and \ref{fig:dmi_sweep}(c). The 
layer-averaged radius $\langle R\rangle$ increases systematically 
with increasing $D$, from approximately \SI{64.5}{\nano\metre} at 
$D=0$ to more than \SI{71}{\nano\metre} at 
$D=\SI{0.6}{\milli\joule\per\metre\squared}$. Over the same 
interval, the layer-averaged domain-wall width $\langle w\rangle$ 
decreases from approximately \SI{7.8}{\nano\metre} to 
\SI{7.2}{\nano\metre}. Thus, at fixed anisotropy, increasing the 
effective interfacial DMI not only selects the wall chirality but 
is accompanied by a systematic expansion of the skyrmion radius 
and a narrowing of the fitted domain wall, which is in agreement 
with~\cite{wang2018a, buttner2018}.

These calculations show that DMI is not required for the 
existence of the relaxed type~1 state under the particular 
geometry, field, material parameters, and initialization 
considered here. It nevertheless has a strong influence on the 
internal wall structure and on the equilibrium length scales of 
the relaxed skyrmion.

\subsection{Classification of relaxed states across the material-parameter space}
\label{sec:classification-of-relaxed-states}

The depth-resolved calculations establish the three-dimensional 
structure of individual bubbles, but they are computationally 
expensive for a broad material-parameter search. We therefore use 
the reduced single-cell model to examine the relaxed states 
across the $(K_{\mathrm{eff}},\, D)$ parameter space.

\begin{figure}[htb!]
	\sffamily
	\centering
	\begin{minipage}{\columnwidth}
		\textbf{(a)}
		\includegraphics[width=\columnwidth]
		{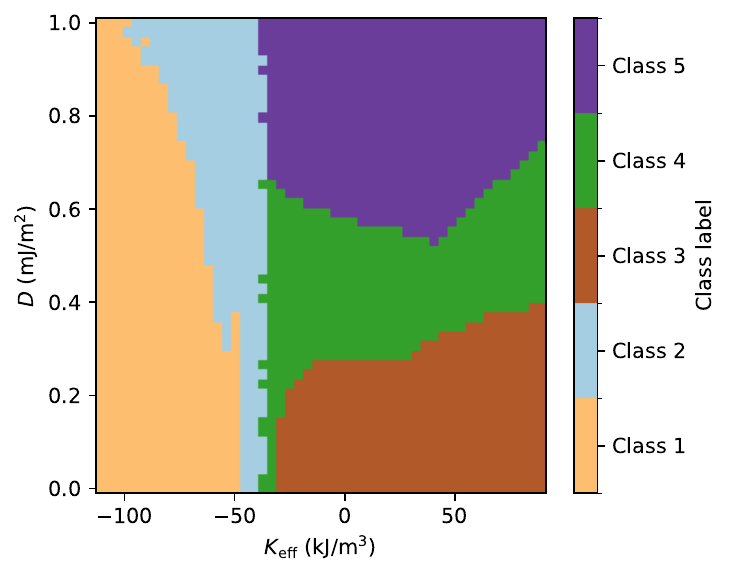}
	\end{minipage}
	\vspace{0.1cm}
	\begin{minipage}{\columnwidth}
		\textbf{(b)}
		\includegraphics[width=\columnwidth]
		{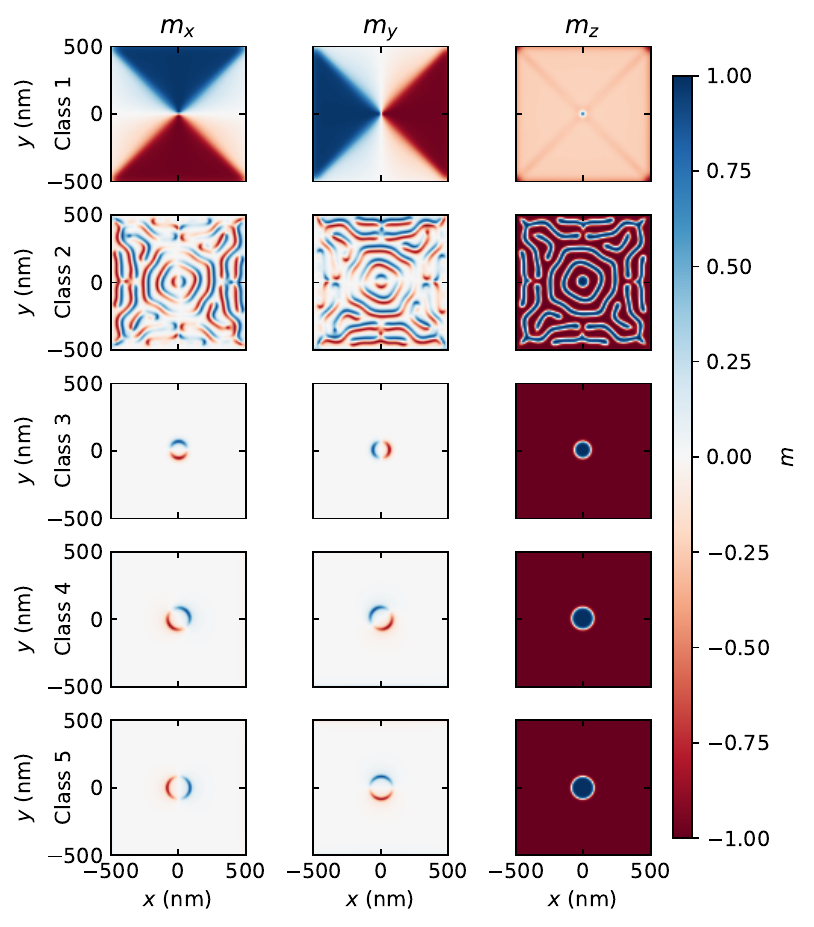}
	\end{minipage}

	\caption{Classification of the relaxed magnetic textures 
	obtained from the reduced single-cell parameter sweep. 
	\textbf{(a)} Unsupervised classification in the 
	$(K_{\mathrm{eff}},\, D)$ parameter space. The colors denote 
	the five physically interpreted classes obtained from 
	clustering the autoencoder latent representation.
	\textbf{(b)} Representative magnetization configurations 
	for	Classes~1--5. Rows correspond to the five classes and 
	columns show the $m_x$, $m_y$, and $m_z$ components, 
	respectively. Class~1 is predominantly in-plane, Class~2 
	contains maze-domain configurations, and Classes~3--5 
	correspond to isolated skyrmion-like states with 
	predominantly Bloch-like, mixed Bloch--N\'eel, and 
	predominantly N\'eel-like domain-wall	character, 
	respectively.}
	\label{fig:phase-diagram}
\end{figure}

The unsupervised classification identifies five groups of 
magnetic configurations, shown in 
Fig.~\ref{fig:phase-diagram}(a). The machine-learning analysis is 
used only for this classification of texture type. The fitted 
quantities $R$, $w$, and $\gamma$ discussed in 
Sec.~\ref{sec:profile_fitting} are obtained independently from 
the analytical skyrmion profile and are not outputs of the 
machine-learning model.

The five classes identified by the unsupervised procedure 
correspond to distinct representative magnetic states. Their 
distribution in the ($K_\mathrm{eff}, \, D$) plane is consistent 
with the expected role of effective anisotropy and DMI, as shown 
in Fig.~\ref{fig:phase-diagram}(a).

Class~1 appears in the region of strongly negative 
\(K_\mathrm{eff}\). In this region, the effective anisotropy 
favors an in-plane magnetization direction, so a perpendicular 
magnetic background is not established. As a result, isolated 
skyrmion-like textures are not stabilized, even when \(D\) is 
increased. The representative state in 
Fig.~\ref{fig:phase-diagram}(b) exhibits a vortex-type 
configuration, with the magnetization predominantly lying in the 
film plane and only a weak out-of-plane component. This behavior 
is also reflected in Fig.~\ref{fig:phase-diagram}(a), where 
Class~1 extends across the full range of \(D\) at the most 
negative values of \(K_\mathrm{eff}\).

Class~2 occupies an intermediate region between the in-plane 
state and the isolated-skyrmion region, it appears for weakly 
negative values of $K_\mathrm{eff}$. As a result, the relaxed 
state forms maze-domain configurations, as shown in 
Fig.~\ref{fig:phase-diagram}(b) by Class~2. In this region, 
domain walls are present throughout the film, but the magnetic 
background is not sufficiently uniform for isolated skyrmions to 
be clearly stabilized.

The remaining three classes correspond to isolated skyrmion-like 
states. Their \(m_z\) components show a localized core surrounded 
by an opposite background, while the main difference between the 
classes appears in the in-plane magnetization. This is expected 
from the ansatz discussed in Sec.~\ref{sec:profile_fitting}, 
where the in-plane components along a radial cut depend on the 
helicity through \(m_x \propto \cos\gamma\) and \(m_y \propto 
\sin\gamma\).

Since the clustering was performed using the \(m_x\) component, 
the separation between Classes~3--5 mainly reflects differences 
in the spatial distribution of \(m_x\) within the domain wall. 
For a Bloch-type skyrmion (\(\gamma \approx \pi/2\)), the 
in-plane magnetization is predominantly tangential to the domain 
wall, whereas for a N\'eel-type skyrmion (\(\gamma \approx \pi\)) 
it is predominantly radial. These different wall orientations 
produce distinct spatial patterns in the \(m_x\) component across 
the full skyrmion texture. Class~4 lies between these two 
limiting cases and represents a hybrid Bloch--N\'eel 
configuration, with both tangential and radial components present.

The progression from Class~3 to Class~5 therefore reflects the 
gradual rotation of the domain-wall magnetization from Bloch-like 
to N\'eel-like character. This is consistent with the helicity 
evolution discussed in Sec.~\ref{sec:D-sweep}, where increasing 
interfacial DMI rotates the in-plane wall magnetization towards 
the N\'eel chirality favored by the chosen sign of \(D\). Since 
this evolution is continuous, the boundaries between Classes~3, 
4, and~5 should not be interpreted as sharp physical phase 
boundaries. Rather, they represent a discrete classification of a 
continuously evolving domain-wall structure, and their precise 
location depends to some extent on the clustering procedure.

\subsection{Fitted radius, wall width, and helicity across the isolated-skyrmion region}
\label{sec:fitted-radius-wall-width-helicity}

We next analyze the positive-$K_{\mathrm{eff}}$ isolated-skyrmion 
region using the analytical profile fit described in 
Sec.~\ref{sec:profile_fitting}. This analysis is performed 
independently of the machine-learning classification. For each 
relaxed state, the simulated $m_x$, $m_y$, and $m_z$ line 
profiles are fitted simultaneously to extract the radius $R$, 
domain-wall width $w$, and helicity $\gamma$.

\begin{figure}[htb!]
	\includegraphics[width=\linewidth]{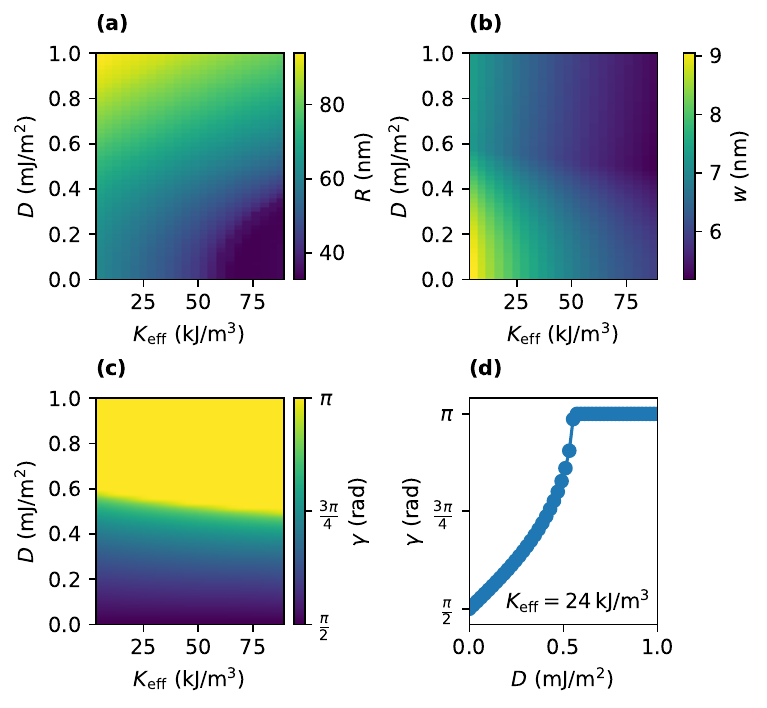}
	\caption{Parameters obtained by fitting the analytical 
	skyrmion profile to the relaxed states in the 
	positive-$K_{\mathrm{eff}}$ isolated-skyrmion region.
	\textbf{(a)} Skyrmion radius $R$, which increases with 
	increasing $D$ and decreases with increasing 
	$K_{\mathrm{eff}}$.
	\textbf{(b)} Domain-wall width $w$, which generally decreases 
	as either $D$ or $K_{\mathrm{eff}}$ is increased.
	\textbf{(c)} Helicity $\gamma$, showing a continuous 
	evolution from the Bloch-like limit, $\gamma \approx \pi/2$, 
	towards the N\'eel chirality, $\gamma \approx \pi$, favored 
	by positive DMI.
	\textbf{(d)} Line cut of $\gamma$ as a function of $D$ at 
	$K_{\mathrm{eff}} \approx 24~\mathrm{kJ\,m^{-3}}$, 
	highlighting the smooth Bloch--N\'eel crossover.}
	\label{fig:fitted_maps}
\end{figure}

Figure~\ref{fig:fitted_maps}(a) shows the resulting radius map. 
Across the analyzed region, the fitted radius ranges 
approximately from \SI{35}{\nano\metre} to more than 
\SI{90}{\nano\metre}. Two systematic trends are evident: $R$ 
increases with increasing $D$ and decreases with increasing 
$K_{\mathrm{eff}}$. The largest skyrmions therefore occur at 
relatively strong DMI and weaker effective perpendicular 
anisotropy, while the smallest occur at weak DMI and large 
$K_{\mathrm{eff}}$.

The domain-wall width exhibits a different parameter dependence 
[Fig.~\ref{fig:fitted_maps}(b)]. The fitted values span 
approximately \SIrange{5.5}{9}{\nano\metre}, with the widest 
walls occurring towards small $D$ and small $K_{\mathrm{eff}}$. 
Increasing $K_{\mathrm{eff}}$ narrows the wall, and the smallest 
values are found where both $D$ and $K_{\mathrm{eff}}$ are large.

The helicity map provides the clearest indication of the change 
in domain-wall character [Fig.~\ref{fig:fitted_maps}(c)]. At 
$D=0$, the isolated skyrmions remain close to the Bloch 
configuration, $\gamma\simeq\pi/2$. Increasing $D$ produces a 
continuous increase in $\gamma$ through mixed Bloch--N\'eel 
states until the fitted helicity approaches $\pi$. The line cut 
at $K_{\mathrm{eff}}\simeq\SI{24}{\kilo\joule\per\metre\cubed}$ 
shown in Fig.~\ref{fig:fitted_maps}(d) makes this continuous 
crossover explicit: $\gamma$ evolves smoothly rather than 
undergoing an abrupt change between the Bloch and N\'eel limits.

\subsection{Comparison with the experimentally observed skyrmion 
size}
\label{sec:comparison-with-experiment}

The DyCo$_3$ measurements reported in Ref.~\cite{chen2020} 
identify a characteristic core radius of approximately 
$\SIrange{35}{42}{\nano\metre}$ depending on profile direction 
(fit uncertainty $\pm\SI{5}{\nano\metre}$). These values lie 
towards the smaller-radius part of the simulated 
isolated-skyrmion region in Fig.~\ref{fig:fitted_maps}(a). The 
calculated radius map therefore constrains combinations of $D$ 
and $K_{\mathrm{eff}}$ that are compatible with the 
experimentally observed lateral length scale.

The comparison does not determine a unique pair of material 
parameters. As shown in Fig.~\ref{fig:fitted_maps}, the fitted 
radius and domain-wall width are both sensitive to $D$ and 
$K_{\mathrm{eff}}$: increasing $D$ tends to enlarge the isolated 
texture, whereas increasing $K_{\mathrm{eff}}$ reduces its 
radius, while the wall width generally decreases as either 
parameter is increased. Consequently, the lateral dimensions can 
provide useful constraints on the micromagnetic parameter range, 
particularly when the remaining material parameters are known 
independently, but they do not constitute a unique size-based 
signature of finite DMI.

This non-uniqueness is important when interpreting X-ray 
measurements. The experimentally observed radius alone does not 
establish the internal domain-wall structure or the role of DMI. 
Moreover, as demonstrated by the zero-DMI states discussed above 
in Sec.~\ref{sec:topologocally-distinct-bubble-states}, magnetic 
textures with closely similar projected $m_z$ profiles can have 
different in-plane wall structures. Normal-incidence measurements 
that are dominated by the projected out-of-plane magnetization  
therefore cannot, by themselves, resolve this ambiguity. 
Measurements with additional sensitivity to the in-plane 
magnetization are required to determine the wall structure more 
directly. In Sec.~\ref{sec:simulated-imaging-contrast}, we show 
that a tilted X-ray geometry provides such sensitivity and 
distinguishes the continuously wound type~1 and type~2 
configurations considered here.

\subsection{Simulated imaging contrast of the two bubble states}
\label{sec:simulated-imaging-contrast}

The type~1 and type~2 bubbles have closely similar out-of-plane 
magnetization profiles despite their different in-plane wall 
structures and layer-resolved topology. We therefore evaluate how 
this distinction is represented by several simulated 
magnetic-imaging contrasts with the same two relaxed zero-DMI 
configurations, using \texttt{mag2exp}~\cite{holt2025}. These 
simulations can act as a reference for further experiments.

\begin{figure}[htb!]
	\includegraphics[width=1.1\linewidth]{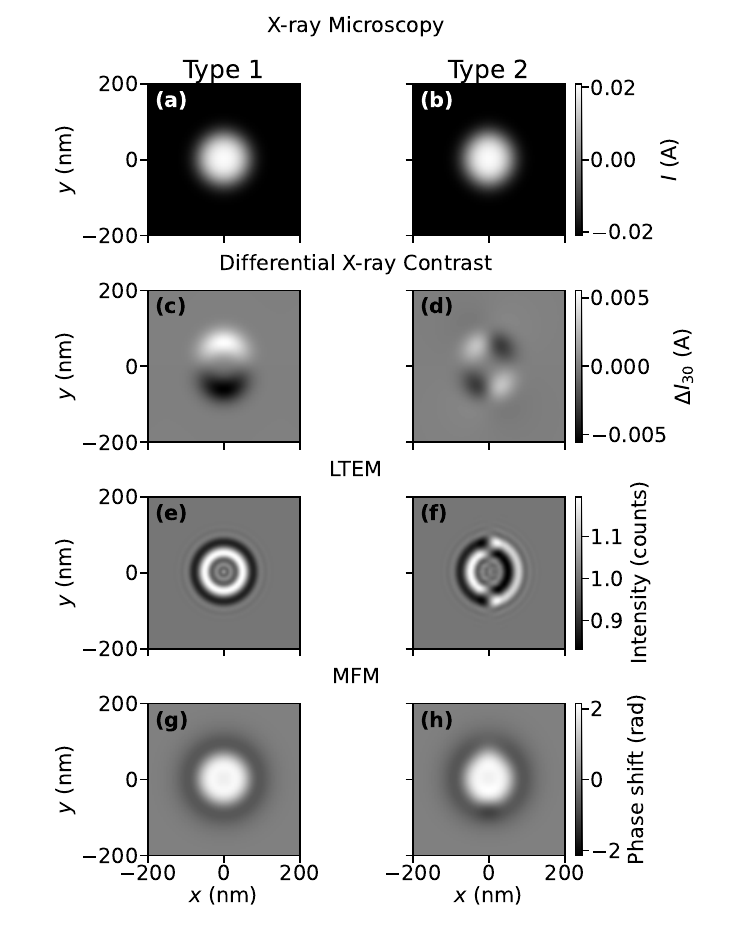}
	\caption{Simulated imaging contrast of the type~1 and type~2 
	bubbles. (\textbf{a}, \textbf{b}) Normal-incidence X-ray 
	microscopy contrast, for which the two configurations produce 
	nearly indistinguishable projected signals because of their 
	closely similar out-of-plane magnetization profiles. 
	(\textbf{c}, \textbf{d}) Differential X-ray contrast		
	$\Delta I_{30}=I(+30^\circ)-I(-30^\circ)$ obtained for 
	opposite $30^\circ$ tilts in the $xz$ plane. The tilted-beam 
	geometry reveals distinct contrast symmetries for the 
	continuously wound type~1 state and the Bloch-line-containing 
	type~2 state, providing a clear	X-ray-based distinction 
	between the two configurations. (\textbf{e}, \textbf{f}) LTEM 
	Fresnel contrast, showing an approximately rotationally 
	symmetric ring for the type~1 bubble and a pronounced	
	breaking of rotational symmetry for	the type~2 bubble, 
	consistent with the Bloch-line-like interruptions of its 
	domain wall. (\textbf{g}, \textbf{h}) MFM phase shift. The 
	type~1 state gives a nearly circularly symmetric response, 
	whereas the type~2 state develops an additional asymmetric 
	domain-wall feature arising from the different stray-field 
	distribution associated with its broken wall symmetry.}
	\label{fig:imaging}
\end{figure}

Figures~\ref{fig:imaging}(a) and \ref{fig:imaging}(b) show the 
normal-incidence X-ray microscopy contrast. In this geometry, the 
magnetization is integrated along the film normal, and the two 
states produce nearly indistinguishable projected signals, 
consistent with their closely similar out-of-plane magnetization 
profiles. Both images show the same core polarity and comparable 
lateral dimensions, so that normal-incidence X-ray microscopy 
alone does not provide a clear distinction between the two bubble 
configurations.

A qualitatively different response is obtained when the viewing 
direction is tilted. Figures~\ref{fig:imaging}(c) and 
\ref{fig:imaging}(d) show the differential X-ray contrast $\Delta 
I_{30}\,=\,I(+30^\circ)-I(-30^\circ)$, constructed from opposite 
$30^\circ$ tilts in the $xz$ plane. Whereas the type~1 bubble 
exhibits a predominantly two-lobed, dipolar-like contrast, the 
type~2 bubble produces a four-lobed pattern. The differential 
tilted-beam contrast therefore provides a clear distinction 
between the two configurations that is absent at normal incidence.

A strong distinction is obtained in the simulated LTEM Fresnel 
images [Figs.~\ref{fig:imaging}(e) and \ref{fig:imaging}(f)]. For 
the type~1 state, the projected magnetic induction produces an 
approximately rotationally symmetric ring-like contrast. The 
type~2 state instead exhibits a pronounced breaking of this 
symmetry, with the ring separated into two sector-like regions. 
Under the present imaging conditions, LTEM therefore provides a 
clear distinction between the two simulated wall structures.

The simulated MFM phase shifts are shown in 
Figs.~\ref{fig:imaging}(g) and \ref{fig:imaging}(h). The type~1 
state again gives an approximately circularly symmetric response, 
whereas the type~2 state develops an additional asymmetric 
feature near the domain wall. The difference is less pronounced 
than in LTEM and should be interpreted more cautiously because 
the MFM response depends on the tip model, lift height, and 
spatial resolution.

These calculations demonstrate that the near-equivalence of the 
projected out-of-plane magnetization does not preclude a 
distinction between the two bubble states in magnetic imaging. 
Normal-incidence X-ray microscopy remains insensitive to their 
different domain-wall configurations, whereas the differential 
contrast obtained from opposite $30^\circ$ viewing directions 
provides a clear X-ray-based discrimination between the type~1 
and type~2 states. LTEM independently resolves their distinct 
in-plane domain-wall structures, while MFM provides a more 
indirect and comparatively subtle signature of the difference 
between the two configurations.

\section{Conclusions}
\label{sec:conclusions}

We have investigated the metastability, topology, and 
three-dimensional domain-wall structure of magnetic bubbles in 
ferrimagnetic DyCo$_3$ thin films. At zero DMI, two distinct 
relaxed local minima are obtained for the same material 
parameters despite their closely similar out-of-plane 
magnetization profiles. The continuously wound type~1 state 
maintains $|Q|\simeq1$ throughout the film, whereas the type~2 
state contains Bloch-line-like wall interruptions and exhibits a 
strongly reduced layer-resolved topological charge over most of 
the film interior. Thus, similar projected $m_z$ contrast can 
conceal markedly different internal magnetic structures.

For the type~1 state, layer-resolved fitting reveals an 
approximately cylindrical texture with a helicity that varies 
continuously through the film thickness even at $D=0$, consistent 
with finite-thickness demagnetizing effects. Increasing positive 
interfacial DMI progressively biases the wall towards the 
selected N\'eel chirality and modifies the relaxed radius and 
domain-wall width. A reduced single-cell parameter sweep further 
separates in-plane, multidomain, and isolated-skyrmion regimes, 
while analytical fitting within the isolated region resolves a 
continuous Bloch-to-N\'eel evolution with increasing $D$. 
Comparison with the experimental skyrmion radii constrains 
combinations of $K_{\mathrm{eff}}$ and $D$ but does not uniquely 
determine either parameter.

Finally, simulated imaging shows that, although the two bubble
states remain nearly indistinguishable under normal-incidence
projected out-of-plane X-ray microscopy, the differential contrast
obtained from opposite $\pm30^\circ$ viewing directions
provides a clear distinction	between the two configurations.
LTEM independently resolves their different in-plane domain-wall
structures, while MFM provides a more subtle, tip-dependent
signature. Together, these results establish complementary
experimental routes for distinguishing continuously wound
type~1 bubbles from Bloch-line-containing type~2 states.

\par
\vspace*{1\baselineskip}
\begin{acknowledgments}
	This work is supported by Higher 
	Education Commission and Deutscher Akademischer 
	Austauschdienst grant No. 57630247.
\end{acknowledgments}

\section*{Author contributions}
KZ, SH, ML, GM, DL and HF conceived the study. KZ, SH and ML performed the micromagnetic simulations, data analysis and machine-learning-based classification. All authors contributed to discussing the results and writing of the manuscript.

\section*{Data availability}
Data and code to reproduce all results will be made available together with the
final publication.

\bibliography{paper-DyCo}

\end{document}